\documentclass[aps,pre,reprint,superscriptaddress,amsmath,amssymb]{revtex4-2}

\usepackage{graphicx}
\usepackage{soul,xcolor}
\usepackage{lineno}
\usepackage[colorlinks=true,allcolors=blue]{hyperref}

\newcommand{\jrp}[1]{\textcolor{black}{#1}}

\newenvironment{ethics}{\section*{Ethics statement}}{}
\newenvironment{aiDeclaration}{\section*{Declaration of AI use}}{}
\newenvironment{contributions}{\section*{Author contributions}}{}

\begin{document}

\title{Does manoeuvring help an intruder move against a crowd?}

\author{Elambirai Ravichandran}
\email{am24d015@smail.iitm.ac.in}
\affiliation{Department of Applied Mechanics and Biomedical Engineering, Indian Institute of Technology Madras, India, 600036}
\affiliation{Center for complex systems and dynamics, Indian Institute of Technology Madras, India, 600036}

\author{Jitendra Paliya}
\affiliation{Department of Chemical Engineering, Indian Institute of Technology Bombay, India, 400076}

\author{Jason R. Picardo}
\affiliation{Department of Chemical Engineering, Indian Institute of Technology Bombay, India, 400076}

\author{Danny Raj M}
\email{danny@iitm.ac.in}
\affiliation{Department of Applied Mechanics and Biomedical Engineering, Indian Institute of Technology Madras, India, 600036}
\affiliation{Center for complex systems and dynamics, Indian Institute of Technology Madras, India, 600036}

\begin{abstract}
How should an agent move against a crowd: \jrp{push through by constantly attempting to move in the direction of its goal}, or actively choose manoeuvres based on its surroundings? We study a single intruder moving against a crowd in a two-dimensional periodic domain, with all agents governed by a social-force model\jrp{, involving a desired direction of motion and short-range collision-avoiding repulsive interactions.} The intruder selects its \jrp{current desired direction} of motion using a deterministic policy that maps the angular position of its nearest neighbour within a sensing radius to one of four \jrp{desired} directions. 
We enumerate all policies within the restricted policy space and compare their net forward displacement across seven crowd densities and multiple crowd configurations ($\mathcal{O}(10^3)$) in each density. 
We find that the \textit{naive} intruder, \jrp{which never alters its desired direction}, travels the farthest. \jrp{Constantly attempting to move in the direction of its goal}, despite the changing crowd neighbourhood offers the highest average displacement across all realisations at every crowd density. \jrp{An analysis of individual realizations shows, however, that active manoeuvring can outperform the naive strategy for particular crowd configurations.}
Trajectories indicate that whether a manoeuvre is beneficial depends on the crowd configuration and the available free space beyond the nearest neighbour -- information \jrp{that} the intruder's \jrp{policy does not consider}. 
The naive strategy is therefore the best a nearest-neighbour navigator can do on average, while exploiting crowd structure requires sensing beyond the nearest neighbour.

\end{abstract}


\maketitle

% \linenumbers

%%%%%%%%%%%%%%%%%%%%%%%%%%%%%%%%%%%%%%%%%%%%%%%%%%%%%%%%%%%%%%%%%%%
\section{Introduction}
\label{sec:intro}
The movement of a pedestrian through a crowd is bound to be irregular, owing certainly to the frequent changes in motion caused by near-collisions but presumably also to a navigation strategy. Consider an intruder attempting to move in a direction opposite to the motion of a dense crowd. It is natural to expect an intelligent intruder---human, animal, or AI-endowed robot---to actively sense its surroundings and manoeuvrer through the crowd. However, it is also conceivable that an agent can make progress by simply bumping its way through without any active strategy (a bump could be a physical collision or a temporary change of motion made to avoid a collision). A pedestrian using a smartphone is a good approximation to such a naive intruder. Now, since an intelligent strategy typically requires expenditure of resources (usage of cognitive bandwidth in a human, and battery power to run sensors and control loops in a robot~\cite{trautman2015robot,mehta2016autonomous}), it is important to ask if its use always leads to faster progress, or whether the naive approach can produce equivalent or even better performance in sufficiently disordered crowds. Here, we address this question in the simple context of agents moving in accordance with a social force model, augmented with a simple navigation strategy for the intruder. 
% can result in a weak payoff or even poorer performance than using no strategy at all (beyond collision avoidance). 

It is important to clarify that we are not attempting here to build an accurate model of how a pedestrian moves in a real crowd. Nor are we trying to develop an efficient strategy for robot navigation. Rather, we wish to understand whether the use of a navigation strategy over and above \jrp{short-range} collision-avoidance always confers an advantage, or not. With this aim, we use a simple social-force model~\cite{helbing_social_1995, Zanlungo2011SFM_extented, ferrer2013social_robot} for motion, along with simple policies for navigation, ignoring the many complex behaviours exhibited by pedestrians in a real crowd~\cite{corbetta2023physics, murakami2021mutual}. Much work on pedestrian movement in crowded environments has been done, including experiments that show how pedestrians avoid collisions based on their relative position and angle of the encounter~\cite{moussaid2009experimental,nicolas2019mechanical}, the anticipated time to collision~\cite{karamouzas_universal_2014}, and the dynamic crowd configuration~\cite{kretz_experimental_2006, moussaid2012traffic, feliciani2016empirical}. Sophisticated models have also been developed using visual heuristics to select walking direction and speed \cite{moussaid_how_2011, moussaid2012traffic} and cognitive heuristics to make discrete movement decisions \cite{seitz2016cognitive}. In robotics, various strategies have been developed for navigation in crowded environments, such as reciprocal collision avoidance\cite{van2011reciprocal} and switching between predefined closed-loop policies based on predictive simulations~\cite{mehta2016autonomous}. Now, employing a navigation strategy probably confers a range of benefits, apart from the rate of progress, such as reduction in crowd disruption or minimization of harmful collisions. Such benefits could, by themselves, justify the use of an active navigation strategy in robots or explain its emergence in living crowds. We set aside such considerations in this work and focus on just the extent of progress of the intruder against the crowd.
% and ask whether manoeuvring via a systematic policy helps an intruder move against a crowd.
 
The crowd, in this work, is a group of agents in a two-dimensional periodic domain, moving in accordance with the social force model (Sec.~\ref{sec:model}). The instantaneous velocity of the agent is determined by a competition between its inertia (which sets its relaxation timescale), inter-agent repulsive forces (that model collisions or short-range collision avoidance), and a force in the desired direction of motion (Sec.~\ref{sec:forcemodel}). For the agents composing the crowd, the desired direction is always westward (negative $x$ direction).  For the intruder, however, the desired direction can be adjusted in accordance with a policy based on the angular location of its nearest neighbour (Sec.~\ref{sec:decision}). In this context, the naive intruder would have its desired direction set eastward (positive $x$ direction), opposite to that of the crowd, regardless of the location of its nearest neighbour. A strategic intruder, in contrast, would use a fixed policy, such as to change its desired-direction to the north (positive $y$ direction) when a crowd-agent blocks its path eastward. Discretizing the neighbourhood of the intruder into four sectors and considering four different desired-directions, yields 64 distinct possible policies, including the naive null policy. We adopt each of them in turn and track the eastward progress of the intruder. A large ensemble of randomly initialized simulations are performed to obtain good statistics (Sec.~\ref{sec:sims}). 

Remarkably, we find that the null policy typically results in the most progress, outperforming other policies by a significant margin (Sec.~\ref{sec:results}). While the runner-up navigation policies can sometimes outperform the naive strategy of simply bumping through the crowd, the latter does better on the average (Sec.~\ref{sec:avg}). To understand this behaviour, we \jrp{examine} selected initial crowd configurations and contrast the trajectories of intruders following different policies (Sec.~\ref{sec:traj}). We find that neighbour-dependent manoeuvres are beneficial only in limited crowd configurations, so that when the crowd is dense and highly disordered the naive null policy wins out. By showing that a navigation strategy does not typically confer an improvement in performance, our work highlights the importance of understanding the circumstances under which the investment in an intelligent navigation strategy pays off. We conclude with a discussion of such questions and suggestions for future work (Sec.~\ref{sec:conclusions}).

\section{Model and simulation}
\label{sec:model}

\subsection{Intruder and crowd dynamics}\label{sec:forcemodel}
\begin{figure*}[!t]
  \centering
  \includegraphics[width=\linewidth]{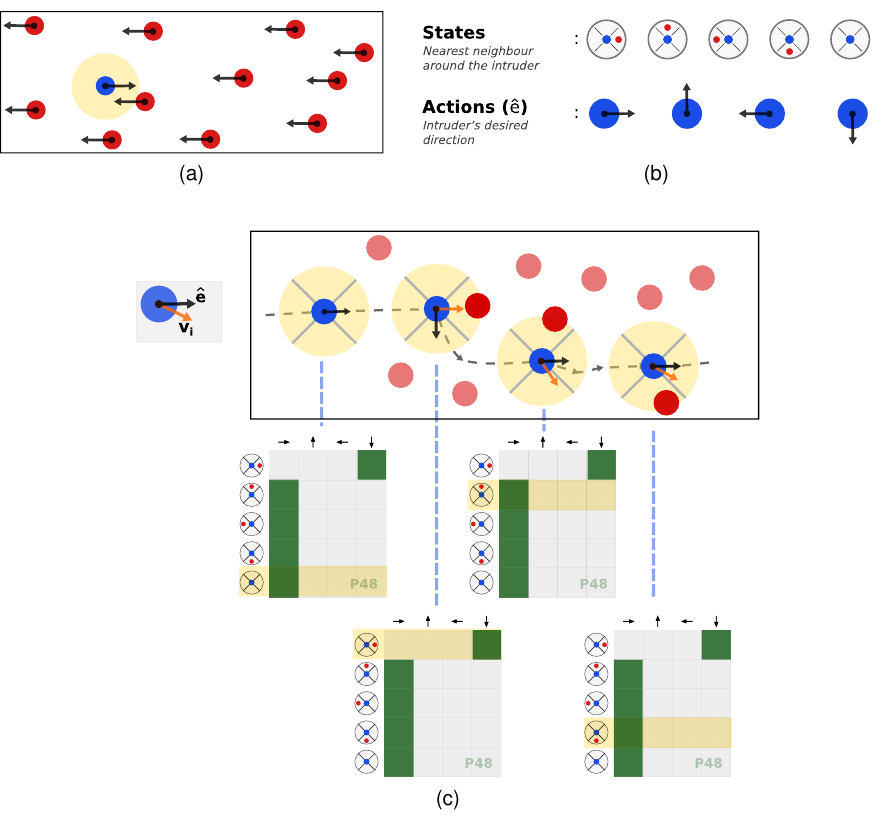} % eps for latex and pdf/png/jpg for pdflatexin
  \caption{(a) A two-dimensional periodic domain containing a single intruder (\textcolor{blue}{blue}) moving through a counter-flowing crowd of agents (\textcolor{red}{red}). Arrows indicate the desired directions of motion, and the shaded region around the intruder denotes its sensing region, within which it can detect other crowd agents. (b) The state of the intruder is defined by the position of its nearest neighbour relative to the intruder, represented by four sectors. The available actions are changes in the desired direction along the four cardinal directions. (c) Schematic of the intruder navigating through the crowd and encountering different states as the local crowd configuration changes. The dotted line shows the trajectory of the intruder starting from the left side of the domain and moving in the $+x$ direction. The intruder selects an action from its navigation policy for each state (here we illustrate using policy P48); the shaded cell in each row of the policy table indicates the selected action.}
  \label{fig:model} % unique label
\end{figure*}

We study the motion of a \textit{single} circular intruder navigating through a \textit{counter-flowing crowd} in a rectangular two-dimensional periodic domain of dimensions $L_x \times L_y$, as illustrated in figure~\ref{fig:model}(a). The crowd consists of $N-1$ agents moving in a direction opposite to the desired direction of the intruder. This setup is related to the commonly studied bidisperse collective, in which two groups of agents move toward opposite goals~\cite{Helbing2000FreezingSystem,McDermott2019DynamicDisorder,Reichhardt2018VelocitySystems,danny_raj_moving_2021,nabeel2022disentangling,Masila2023EmergenceMemory}. Here, however, we focus on a single intruder interacting with the counter-flowing crowd. The motion of the crowd agents is modelled using the standard social force framework, as described below.

\begin{equation}
  m\frac{d\mathbf{v_i}}{dt} = \frac{m}{\tau}(s_{0}\mathbf{\hat{e}} - \mathbf{v_i}) + \sum_{\forall j \neq i} - A(d_{ij} - d)^{-B}\mathbf{\hat{d}_{ij}}
  \label{Eqn:SFM}
\end{equation}

The intruder desires to move in the positive x-direction as much as possible, while the crowd desires to move in the negative x-direction. This is captured by the choice of the term $\hat{\mathbf e}_i$ in the equation~\ref{Eqn:SFM}. Crowd agents take $\hat{\mathbf e}_i = \hat{\mathbf e}_{-x}$ while the intruder agent, in principle, can take $\hat{\mathbf e}_i = \hat{\mathbf e}_{+x}$. This would indeed be the case if the intruder agent were \textit{naive} and did not make any active decisions to manoeuvre through the crowd.
However, we introduce an additional decision-making layer for the intruder agent which allows it to select $\hat{\mathbf e}_i$ from the action set $\{\hat{\mathbf e}_{\pm x}, \hat{\mathbf e}_{\pm y}\}$. 
A navigation policy is introduced, \jrp{in the form of a} mapping between the local state of the crowd around the intruder and the \jrp{choice of action}. More details are provided in the subsequent section.

All the agents in our simulations have the same desired speed $s_{0}$. $\tau$ is the relaxation time-scale that controls how rapidly an agent responds to changes in $s_{0}\hat{\mathbf e}_i$. $d_{ij}$ is the centre-to-centre separation between agents, and the vector $\hat{\mathbf d}_{ij}$ points from agent $i$ toward $j$. The negative sign indicates that the interaction is repulsive. Parameter values used for the simulations are listed in Table~\ref{tab:params}.

In every realisation, agents are randomly positioned in the 2D domain and their initial speeds are set to zero. When the intruder encounters the crowd, the interaction term in equation~\ref{Eqn:SFM} kicks in, slowing the colliding agents and pushing them in the transverse direction as they move past each other \jrp{(any misalignment or perturbation from other surrounding agents will result in the two colliding agents moving past each other)}.
Both the intruder and the crowd agents obey Equation~\ref{Eqn:SFM}; the navigation policy only changes the intruder's desired direction based on its dynamically evolving local-neighbourhood.

The SFM equation is integrated using the velocity-verlet method with a time step ($\Delta t=0.01,\mathrm{s}$). Each simulation is run for a duration of $T=60$ s, chosen to ensure that the intruder completes one cycle along the length of the periodic domain.

% Parameters table
\begin{table}[h]
\centering
\begin{tabular}{llc}
\hline
Quantity & Symbol & Value \\
\hline
Agent diameter (length unit)        & $d$            & 1 \\
Domain size                         & $L_x L_y$ & $30 \times 5$ \\
Mass                                & $m$            & 1 \\
Relaxation time                     & $\tau$         & 0.2 s \\
Desired speed (intruder, crowd)     & $s_0$          & 0.5, 0.5 \\
Repulsion strength, exponent        & $A$, $B$       & 0.2, 3 \\
Repulsion cut-off                    & $r_c$          & $1.5$ \\
Sensing radius                      & $D$            & $1.75$ \\
Decision interval                   & $t_a$   & $\frac{1}{2}\tau = 0.1 s$ \\
Integration time step ($s$)           & $\delta t$     & 0.01 \\
Simulation duration ($s$)             & $T$            & 60 \\
Densities $(\frac{\pi d^2 N}{L_xL_y})$      & $\rho$         & 0.05, 0.10, 0.15, \\ & & 0.2, 0.25, 0.3, 0.35 \\
Realisations per density            &                & 1000 \\
\hline
\end{tabular}
\caption{Parameters used in our study.}
\label{tab:params}
\end{table}

\subsection{Decision-making layer}
\label{sec:decision}
Decision-making by the intruder is modelled as a Markov Decision Process (MDP), where the \textit{action} taken by the intruder is only dependent on the instantaneous \textit{state} of the crowd, with no dependence on its history. 

\paragraph{State:}
The intruder has a sensing distance $D$ within which it recognises the presence of other agents from the crowd. We choose $D>r_c$, so that crowd agents can be sensed well before collision, giving the intruder an opportunity to avoid collisions with the oppositely moving crowd agents.
The intruder also recognises the angular position of the crowd-agent. We consider four regions around the intruder---front, above, below and rear---with each sector spanning $90^\circ$.
This gives rise to five possible states that an intruder can be in, as shown in figure~\ref{fig:model}b, where the nearest crowd agent is either in one of the four sectors around the intruder or outside the sensing region.
Note that, at any time, multiple agents may enter the sensing region of the intruder. However, the intruder only considers the nearest neighbour to determine its state. This deliberate modelling choice keeps the state space compact while retaining the essential local information needed for navigation, as will become useful in the analysis that follows.

\paragraph{Action:}
We restrict the intruder's actions to the four cardinal directions $\{\hat{\mathbf e}_{\pm x}, \hat{\mathbf e}_{\pm y}\}$, shown by arrows in figure~\ref{fig:model}b. An action prescribes the desired direction rather than the agent's instantaneous direction, and therefore a sudden change in $\hat{\mathbf e}_i$ does not result in an abrupt change in the agent's motion. Instead, the agent relaxes toward its new desired direction over the timescale $\tau$, resulting in a smooth change in its direction of motion. This relaxation also allows us to restrict the action space to these four directions without requiring a large number of possible directional actions: intermediate directions can be accessed through the agent's continuous relaxation toward successive desired directions.

\paragraph{Policy:}
A \textit{navigation policy} (P) maps every state the intruder can be in to an action it should take.
This can be visualised as a $5\times4$ matrix, shown as a table in figure~\ref{fig:model}c. Each row has one of the actions selected (coloured box).
Since these actions can be varied independently across every state, corresponding to the different rows of the policy table, a total of $4^5 = 1024$ possible policies obtain. However, since the intruder has an intrinsic desire to move in the +x direction, we restrict the action to the $\hat{\mathbf e}_{+x}$ direction for two of the states: 1) when the crowd agents are far away from the intruder (5th row in the policy) and 2) when they are in the rear (3rd row in the policy). This reduces the total number of policies from which the intruder can choose to $4^3 = 64$.

These 64 policies include a naive null policy, referred to in the text as $P_0$, in which the intruder always chooses the action $\hat{\mathbf e}_{+x}$ irrespective of its local state (the first column is coloured). This is equivalent to the SFM setting without active decision making, wherein the intruder has a fixed desired direction. \jrp{This null policy provides a baseline with which to compare the other state-dependent policies.}

\subsection{Simulation and performance measures}\label{sec:sims}
An intruder takes an action every $t_a$ seconds, with $t_a$ of the same order of magnitude as the relaxation timescale $\tau$ and an order of magnitude higher than the integration time scale $\delta t$.
The selected action is held fixed between decisions, while during this interval the intruder's position and velocity continue to evolve according to Equation~\ref{Eqn:SFM}.
Each of the 64 policies is simulated across 1000 realisations at seven crowd densities. For every realisation which fixes the initial positions and velocities of the intruder and the crowd agents, all the 64 policies are enumerated which allows us to compare the impact of the policy on specific crowd conditions.
The intruder's performance is measured by evaluating the net displacement in the $+x$ direction. A positive displacement indicates progress toward the intruder's goal direction, and a negative displacement indicates net motion in the crowd's direction.

\section{Results and Discussion}
\label{sec:results}

\subsection{The naive policy yields the highest average displacement}
\label{sec:avg}
\begin{figure*}[!t]
  \centering
  \includegraphics[width=\linewidth]{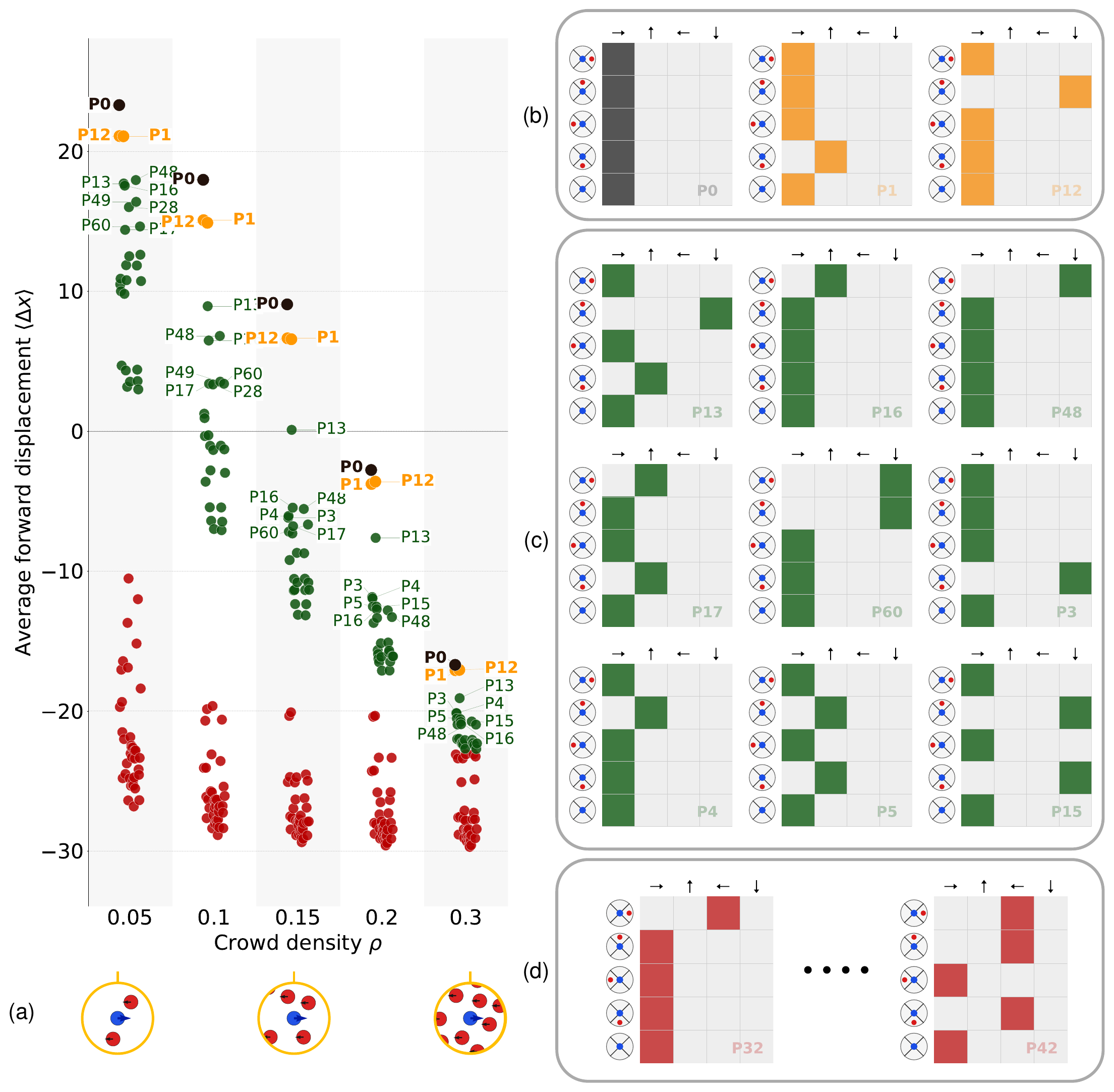} % eps for latex and pdf/png/jpg for pdflatexin
  \caption{(a) Average displacement of the intruder in the goal direction ($+x$) over $1000$ realisations for each of the $64$ policies, shown for different crowd densities. The naive policy P0, which yields the maximum average displacement, is shown in black. Policies P1 and P12, which perform comparably to P0, form the first band and are shown in yellow. The second band, shown in green, comprises policies that perform reasonably well but do not perform as well as those in the first band. The third band, shown in red, comprises the yielding policies, which have the lowest average displacement and cause the intruder to move along with the surrounding crowd. (b–d) Policy tables corresponding to the first, second, and third bands, respectively.}
  \label{fig:avg_disp} % unique label
\end{figure*}

\jrp{We begin by examining how the average forward displacement of the intruder is affected by the choice of policy.
% We investigate how the choice of a policy affects the motion of an intruder through a dynamic crowd. 
Figure \ref{fig:avg_disp}(a) shows the forward displacement, averaged over the ensemble of random realizations of the initial crowd configuration, for all the 64 policies and for various densities. }
Each point in the plot corresponds to the average forward displacement exhibited by the intruder following a particular policy. 
As expected, with increasing densities, the average displacement decreases and the value even goes negative for $\rho\geq0.2$.
Surprisingly, however, we find that for all densities the naive policy has the maximum average displacement.

The 64 policies fall into three distinct bands. The first one consists of the three policies with the highest average displacements: P0 (the naive), and P1 and P12. The latter two policies involve manoeuvres in which the intruder moves away from crowd agents above or below it (see figure~\ref{fig:avg_disp}b); \jrp{owing to their symmetry, these policies yield nearly the same average displacement (the small difference arising from statistical fluctuations).}
At lower densities, there is a noticeable difference between the naive policy P0 and the policies P1 and P12. But as the density increases, this difference in displacement vanishes.

The second band of policies (see figure~\ref{fig:avg_disp}c) contain a variety of different polices: from those that avoid head-on collisions, like P48 or P16 (which are symmetric policies); those that combine features of better-performing policies, such as P13 (a combination of P1 and P12) and P60 (a combination of P12 and P48); those that actively promote collisions, such as P3 and P4; and those that have a net movement upwards or downwards such as P5 and P15.
These policies yield reasonable displacements of the intruder, although not as high as the first band.

\begin{figure*}[!t]
  \centering
  \includegraphics[width=\linewidth]{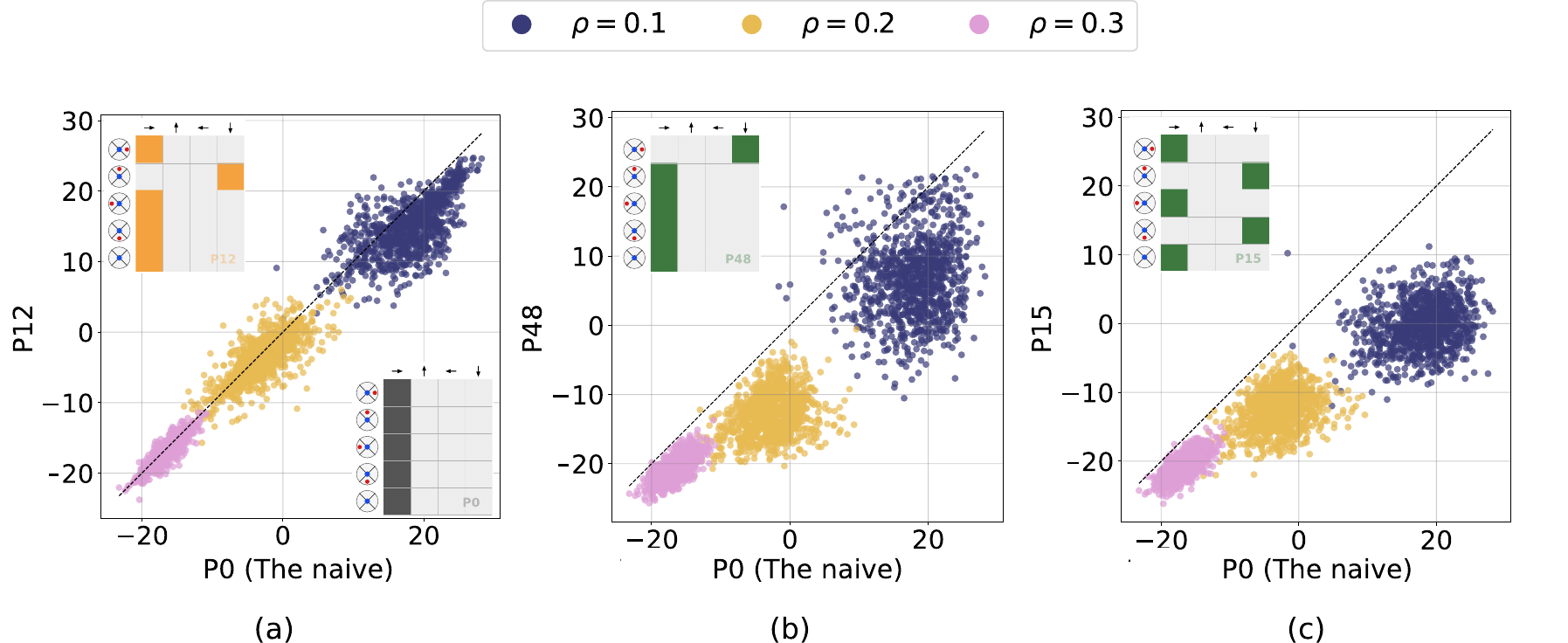} % eps for latex and pdf/png/jpg for pdflatexin
  \caption{Displacement of the intruder for identical initial conditions and crowd configurations under the active manoeuvring policies P12, P48, and P15, compared with the naive policy P0, for three crowd densities ($\rho=0.1$, $0.2$, and $0.3$). Each point compares the displacement obtained under the active manoeuvring policy with that obtained under P0 for the same crowd realisation. The diagonal line indicates equal performance: points above the line correspond to realisations for which the active manoeuvring policy produces greater displacement than P0. (a) P12 vs P0, showing that active manoeuvring outperforms P0 for a subset of realisations across all three densities. (b) P48 vs P0, showing that P48 outperforms P0 at lower densities but performs worse at higher densities. (c) P15 vs P0, showing that P15 rarely outperforms P0 across the three densities.}
  \label{fig:realisation} % unique label
\end{figure*}

The third band of policies (see figure~\ref{fig:avg_disp}d) contain all the policies that has at least one selected action from the third column, which corresponds to moving in the direction of the crowd. We refer to these as \textit{the yielding policies}. When the intruder encounters a crowd state that selects this action, it begins to move in the direction of the crowd and gets absorbed into the moving crowd resulting in the lowest possible displacement values.

Thus, the average performance of a policy strongly depends on whether its actions preserve its forward motion, facilitate a manoeuvre around encounters, or make it yield to the counter-flowing crowd. The naive policy performs best on average because it always maintains its desired forward direction, while policies that yield to the crowd perform poorly.

\subsection{Policy performance depends on the crowd configuration}
\label{sec:traj}
\begin{figure*}[p]
  \centering
  \includegraphics[width=1\linewidth]{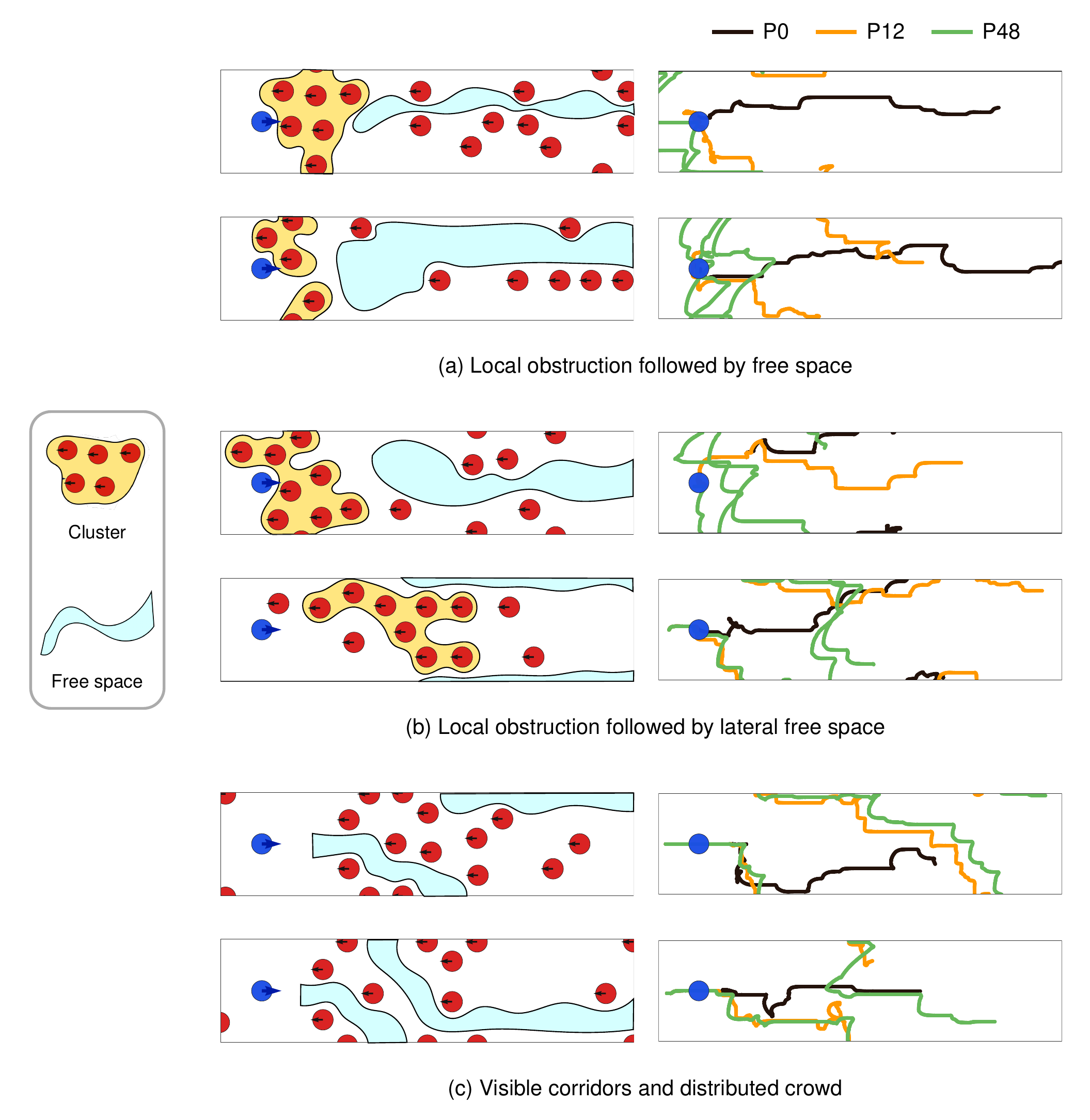} 
  \caption{Trajectories of the intruder following policies P0 (naive), P12, and P48 for selected crowd configurations, illustrating how the effectiveness of a policy depends on the local crowd configuration. (a) The naive policy P0 is advantageous when the intruder encounters a local obstruction with free space available beyond it, allowing it to pass through the obstruction and exploit the available space. Policies P12 and P48 are unable to achieve the same displacement. (b) P12 performs better for configurations similar to those in (a) but with free space available laterally to the intruder's initial path. The resulting trajectories show that P12 makes greater use of this lateral space, whereas P0 continues primarily along its original path. (c) P48 performs better when corridors exist within the crowd, allowing the intruder to navigate through the available free space. In contrast, P0 continues to push through the crowd, resulting in more collisions and reduced forward displacement. Supplementary video available.}
  \label{fig:result_4} % unique label
\end{figure*}
The naive policy performs best on average, but is it the best strategy for every crowd configuration? We address this question by examining how policy performance varies across individual realisations of the initial crowd structure.

Figure~\ref{fig:realisation} compares the total displacement of the intruder following three active manoeuvring policies P12, P48 and P15 with that of the naive policy P0 for every realisation of the crowd structure at different densities. The points above the diagonal line correspond to realisations in which the state-dependent policy produces greater displacement than the naive policy.

We find that policies P12 and P48 can outperform P0 for particular crowd realisations (see figure~\ref{fig:realisation}a, b). P12 retains this behaviour even at higher densities, although the spread of the points around the diagonal decreases. 
This suggests that P0 and P12 become increasingly similar with density, as higher densities produce more frequent head-on encounters and leave less lateral space for P12 to exploit.

In contrast, P48 increasingly underperforms P0 at higher densities (figure~\ref{fig:realisation}b). At higher densities, head-on encounters become more frequent, repeatedly pushing the intruder in the transverse direction and preventing it from progressing forward.
Other policies, such as P15, rarely outperform P0 (figure~\ref{fig:realisation}c).

To study how the choice of policy affects the motion of an intruder under a particular realisation of the crowd structure, we compare the trajectories of the intruder following policies P0, P12, and P48 for selected crowd configurations and identical initial conditions.

Figure~\ref{fig:result_4}a shows examples where the intruder faces a cluster of agents obstructing its path head-on, with free space available beyond the cluster. The naive policy maintains its forward desired direction which allows it to tunnel through this cluster and take advantage of the space available beyond it. In contrast, P12 and P48 move the intruder around the dense cluster and consequently do not reach the available free space.

Figure \ref{fig:result_4}b shows crowd configurations similar to those in \ref{fig:result_4}a, but with free space available laterally to the intruder's \jrp{initial} path. In these cases, the manoeuvre taken by P12 takes the intruder away from the approaching counter-flowing crowd and into the region with the free space, resulting in higher forward displacement than P0. Thus, a manoeuvre that is disadvantageous in one configuration can be beneficial in another, depending on where free space is available.

Figure~\ref{fig:result_4}c shows another type of crowd configuration where the agents in the crowd are distributed in a manner that results in long corridors along the desired direction of the intruder. In this case, P48 performs well by avoiding direct collisions and allowing the intruder to pass through these corridors. The naive policy, on the other hand, maintains its forward direction and encounters the crowd, which slows the intruder down.

These trajectories show how the choice of policy can produce strikingly different sequences of interaction-events within the same crowd configuration leading to very different outcomes. Together with the paired displacement comparison (figure \ref{fig:realisation}), they demonstrate that the benefits and costs of the state-dependent manoeuvres depend sensitively on the surrounding crowd arrangement.

The advantage of the naive policy in terms of the average displacement does not imply that state-dependent manoeuvring is inefficient in every situation. Maintaining the desired forward direction propels the intruder toward the goal, while interactions with the crowd naturally cause deviations from this direction. State-dependent manoeuvres can nevertheless redirect the intruder into regions of accessible free space, but this comes at the risk of reducing forward progress or producing unfavourable subsequent encounters.
Thus, whether a manoeuvre is beneficial depends not only on the local encounter with the nearest crowd agent but also on the subsequent crowd configuration encountered by the intruder.

\section{Conclusion}\label{sec:conclusions}

We began with a simple question: Does an intruder moving against a crowd make faster progress by actively manoeuvring through it? We enumerated all deterministic policies that map the angular position of the nearest neighbour to one of four desired directions, and evaluated them across a range of crowd densities and independent realisations of the crowd structure. The naive strategy which maintained the forward course of the intruder achieved the highest average forward displacement at every density. Thus, within the policy and state space considered here, active manoeuvring does not provide a sufficient gain, on the average, to outweigh the cost of deviating from the goal direction.

At the level of individual realisations, however, the picture is different. Whether an active manoeuvre helps depends strongly on the local crowd structure. Manoeuvring can be advantageous when it redirects the intruder towards lateral openings or corridors formed by the surrounding agents. The nearest-neighbour state used by our policies does not contain this broader/long-range spatial information, and therefore cannot distinguish configurations in which manoeuvring is beneficial from those in which maintaining the forward direction is preferable.

Does active manoeuvring ever pay off, then? Our results suggest that it can, under specific conditions. First, the intruder must perceive more than its immediate neighbourhood. The configurations in which manoeuvring is beneficial have a crowd-structure that extends beyond the nearest agent, such as gaps, lateral openings, and corridors. An agent that can perceive such structure, as pedestrians do through vision~\cite{moussaid_how_2011}, could select a manoeuvre suited to the particular crowd configuration rather than applying the same rule to all encounters. Active manoeuvring may also provide benefits beyond forward progress. For example, fewer or gentler collisions may be important for robots moving among people~\cite{trautman2015robot,mehta2016autonomous}, where preserving the structure of the crowd may itself be a desirable objective. Similarly, when collisions cause substantial slowdowns, avoiding them may improve overall travel efficiency even if it does not increase instantaneous forward displacement.

These results also offer a perspective on why the social force model has described pedestrian dynamics so successfully for three decades~\cite{helbing_social_1995}. The model gives each pedestrian a goal direction and short-range repulsive interactions, without explicitly modelling navigation, yet it reproduces collective phenomena such as lane formation and clogging. If navigation beyond local collision avoidance provides little advantage in dense, disordered crowds, as our results suggest, then pedestrians in such environments may behave, to a good approximation, as goal-directed particles whose motion is shaped primarily by collision-based interactions. In this regime, a model without explicit cognition may therefore suffice.
% lose little.

This argument has important limits. Our crowd agents are themselves modelled using social-force interactions, whereas real pedestrians anticipate collisions~\cite{karamouzas_universal_2014} and adapt their behaviour to their neighbours~\cite{murakami2021mutual}. Nevertheless, our results suggest a useful distinction: social-force descriptions may be sufficient when crowds are dense and disordered, whereas richer cognitive models~\cite{moussaid_how_2011,seitz2016cognitive} become more relevant when the crowd contains exploitable structure that an agent can perceive and harness for more efficient navigation.

\begin{acknowledgments}
ER would like to thank the Ministry of Education, India, for the funding for this project. DR would like to thank the support from New Faculty Initiation Grant (NFIG) at IIT Madras. \jrp{JRP is grateful for financial support from the Industrial Research and Consultancy Centre of IIT Bombay and acknowledges his Associateship at the International Centre for Theoretical Sciences, TIFR, Bengaluru. 
% This work was facilitated by discussions between the authors during the symposium on Fundamentals \& Applications of Micro and Macro Scale Transport Processes at IIT Madras in October 2026. 
}
\end{acknowledgments}

\begin{ethics}
This study is entirely computational and did not involve human or animal subject participants; no ethical approval was required.

\end{ethics}

\begin{aiDeclaration}
Claude Opus 5.5 was used to assist with the literature search and mining of relevant literature for this study and review the early drafts of the manuscript. ChatGPT 5.6 was used for minor editing of the manuscript text. 
\end{aiDeclaration}

\begin{contributions}

Elambirai Ravichandran: Conceptualisation, Methodology, Software, Validation,
Investigation, Visualisation, Writing - original draft.
Jitendra Paliya: Conceptualisation, Methodology.
Jason R. Picardo: Conceptualisation, Supervision, Writing - review and editing.
Danny Raj M: Conceptualisation, Methodology, Supervision, Project administration, Writing - review and editing.
\end{contributions}

% RevTeX uses apsrev4-2 by default; cdbibstyle removed.
\bibliography{TGF_2026}

\end{document}